# Bio–CSM: Constitutive-Set Mechanics for Anisotropic Hyperelastic Biological Soft Tissues

Nasser Firouzi[a], Altaf Ahmad Lone[b], Timon Rabczuk[a,c,*], Xiaoying Zhuang[c,d]

a) *Institute of Structural Mechanics, Bauhaus-University Weimar, Weimar, Germany*

*b) Department of Mechanical Engineering, Indian Institute of Technology Jammu, Jagti, NH-44, Jammu, 181221, India*

c) *Institute of Computational Mechanics and Artificial Intelligence, Fudan University, Shanghai, 200433, China*

*d) Chair of Computational Science and Simulation Technology, Institute of Photonics, Leibniz University Hannover, Appelstraße 11A, Hannover, 30167, Germany*

** Corresponding author, Email address: timon.rabczuk@uni-weimar.de*

## Abstract

Constitutive models are typically constructed from a limited set of mechanical tests, but the correct constitutive fits do not necessarily determine the constituent directions controlling a complicated structural response. We examine symbolic-regression (SR) constitutive candidates and their mechanics coupling with constitutive-set mechanics (CSM) with pressurized, extended, and twisted incompressible arterial-tube benchmarks throughout. Four real families with SR are tested using constant synthetic biaxial CSM testing. These candidates are compared to the original seven-term CSM library, and two of them are included as comparators: a linear fiber model (PLI-QF) and a shape-frozen Softplus model (SPI-QF); the last two are respectively exponential and log-cosh candidates, which are found to be infeasible under the current observational tolerances. There are two incompressible trial deformations recorded, which form an admissible family of Softplus functions. The resulting four numerical fixed-witness potentials are augmented with conservative upper envelopes that are analytically constructed from the exact interval occupation bounds from the existing CSM polynomial terms, as well as an envelope that contains the data-admissible coefficient set and is outward-oriented. The maximum (upper envelope) is 248.816280 N.mm after considering the original data, and 246.724741 N.mm after augmenting the data and under the same set of archived integral certificates and fixed trial states. A separate fiber-asymmetry perturbation exists which cannot be detected in shear-free, normal biaxial stress measurements, but alters the energy of the twist states of the trials (which is an energy change, not an equilibrium torque prediction).

The feasibility assessment is completed by independent stress-tangent tests, parameter-direction sensitivity diagnostics, and a constructive polynomial lower minorant. The study makes a distinction between whether the transfer was made between structural code or transfer codes, the synthetic code versus the experimental, numerical calculations versus conditional certificates, and feasible lower bound machinery versus a new lower bound global certificate. These distinctions establish a reproducible transfer protocol without claiming clinical tissue validation or a newly certified global lower energy.

## 1. Introduction

A constitutive law is a modelling choice, and it is also an equation fitted. In the case of fiber-reinforced soft tissues, some limited biaxial tests can yield several different analytical strain-energy functions despite similar stress curves. Structural loading can probe regions of strain state different from those used in the test program, say, an artery that is being stretched, twisted, and pressurized – not closely represented by the law that fits as best it can to a collection of homogeneous normal stresses. The basic problem is not so much the regression error. It is the transfer of incomplete constructive data onto a construct that is of a mechanical nature (Gasser et al., 2006; Holzapfel et al., 2000; Holzapfel and Ogden, 2010; Sacks and Sun, 2003; Firouzi and Rabczuk, 2022).

In order to overcome this problem, the constitutive-set mechanics (CSM) framework is introduced, which does not rely on any single set of laws that is considered to fit best but rather on an admissible set of laws (Lone et al., 2026). The worn-out artery reference fixtures develop a seven-term non-negative polyconvex energy library with the help of the accompanying information and detect a parameter polytope which is suitable for data; an upper and lower energy certificate is developed for the pressurized, elongated and twined artery with the help of a computer. The achievements are, however, taken as the point of departure rather than set rediscovered here. Specifically, other than its original seven-term global lower certificates, we do not reproduce lower certificates with new criteria for a new material family.

In symbolic regression (SR), on the other hand, a set of interpretable analytic expressions is searched. Depending on the goal, a parsimonious expression can reveal an invariant, a stiffness mechanism and/or a derivative that might be passed to a variational solver. However, a fitted

SR expression might be subject to constitutional restrictions, fail to capture the correct fiber symmetry, or fail to comply with a new test protocol. Robust structural analysis (Flaschel et al., 2021; Linka et al., 2023a; Linka and Kuhl, 2023; Schmidt and Lipson, 2009; Firouzi and Rabczuk, 2026), on the other hand, requires the result of automated discovery to be passed by an independent admissibility gate prior to its use. The problem which is dealt with in this work is that if a family of ansatzs chosen from a given SR ranking, which includes one term that is not in the original CSM library, can be plugged into the ranker with a revocable constitutive test, a non-empty data-admissible parameter set, a mechanically meaningful trial-state analysis and a suitably qualified upper energy result. The question is phrased very specifically so as not to be asking whether SR has discovered the constitutive law for any actual artery.

Four elements repeat the idea of this present contribution: model-family transfer and screening; propagation of data-admissible uncertainty; fiber-direction identifiability under torsion; a structure of computationally inexpensive, archive-conditional Softplus upper envelope. Currently, the baseline of the CSM is frozen. Any following refinements are given their own labels. The broader comparison offers a greater methodological frame of reference than the supplied baseline, yet not a stronger set of “lower” results that have been globally certified, nor new tissue experiments.

The rest of the paper is organized as follows. The critical literature review and the research gap is explained in Section 2. Section 3 is allocated to geometry, material kinematics, and benchmark data. Moreover, Symbolic regression families, two-fiber transfer and constitutive restrictions are discussed in Section 4. In Section 5, data-admissible constitutive-sets and model-screening results are provided. Furthermore, fixed-witness robust potentials and occupation measures are explained in detail in Section 6. In Section 7, an archive-conditional upper-energy envelope for Softplus is discussed. Besides, fiber-symmetry identifiability and torsional sensitivity are elaborated on in the Section 8. Also, Section 9 considers constitutive parameter sensitivity and uncertainty directions. Moreover, technically bounded route to lower certification is done in Section 10. Eventually, concluding remarks are provided in Section 11.

## 2. Critical literature synthesis and research gap

### 2.1. Hyperelastic admissibility, existence, and reference states

Classical finite elasticity introduced the concepts of deformation invariants (Mooney, 1940; Ogden, 1972, 1984), incompressibility (Rivlin, 1951), and distinguished between the nominal and true stresses. Even for simpler isotropic materials, there are many forms of acceptable strain energy that express the material's behavior that are nonlinear, such as chain-network-based laws (Arruda and Boyce, 1993). Mathematically more significant would be the condition of polyconvexity: The existence theory given by Ball also reveals circumstances under which an assumption of convexity of the minors of the deformation gradient allows coercivity and minimization arguments (Ball, 1976). Ciarlet's treatment puts these conditions in the general framework of the nonlinear-elastic boundary-value problem (Ciarlet, 2022). Of course, polyconvexity is already a sufficient constitutive construction, not to be confused, however, with an assurance of global uniqueness of the equilibria or any lower-energy certificate. Reference normalization and hydrostatic pressure are crucial for any transfer method. Measurable residual stress arising from a positive isotropic derivative of an incompressible normalized energy at the reference configuration is not necessarily required: the stress can be proportional to the pressure. Likewise, a tension-only fiber switch is differentiable at its switch point, but it does not have to be twice continuously differentiable at its switch point. For this reason, for tangent checks it is essential to define a domain over which one asserts differentiability.

## 2.2. Arterial structure, multi-axial data, and hidden directions

Tissue anisotropy is not an optional value. Descriptions of the arterial wall and their multi-layered extensions developed as fiber-reinforced descriptions relate the collagen architecture to a tension-dominated, direction-dependent constitutive response (Gasser et al., 2006; Holzapfel et al., 2000, 2004; Firouzi et al., 2025). It has been found from measurements of human coronary artery layers that various layers of the tissue cannot in general be regarded as equivalent mechanical media (Holzapfel et al., 2005). The modelling of the artery is highlighted in the wider survey in the importance of considering residual stress, anisotropy, assumptions of compressibility and physiological loading history (Fung, 1993; Holzapfel and Ogden, 2010; Humphrey, 2002). The biaxial tests are an improvement on the uniaxial calibration testing, but the effect of shear and torsional coupling is not necessarily revealed. With a few exceptions, however, the methodological work in the Sacks approach illustrates clearly what a multiaxial test can see if in-plane shear is introduced (Sacks, 1999; Sacks & Sun, 2003). Patient-specific mechanical modelling, combined with experiments performed on human abdominal aortic tissue, shows that inferred parameters vary with age, disease and anisotropy and have little meaning for, and cannot be transferred to, other patients (Vande Geest et al., 2004, 2006, 2008). The combined extension and torsion problem has also a classical finite-elasticity background (Ogden & Chadwick, 1972). A normal stress-only test can be equally effective with the addition of two symmetric fiber contributions and yet not be responsive to the difference between the contributions. A different, physically interpretable hidden direction feature is considered: the different stiffnesses of the two families in the seven-term library present in the original benchmark.

## 2.3. Symbolic regression and constitutive learning

There are also methods for discovering equations from data that predate the recent methods involving neural networks (automated law discovery, sparse representation of governing equations, Brunton et al., 2016; Schmidt & Lipson, 2009; Udrescu & Tegmark, 2020). Otherwise, inductive-biased neural models can be used as a source for learning symbolic hypotheses from training (Cranmer et al., 2020). The domain knowledge in the search space is shown to be valuable in mechanics, where unsupervised discovery of interpretable hyperelastic laws (Flaschel et al., 2021) and related constitutive-law identification methods for plasticity (Flaschel et al., 2022) demonstrate this. These advances do not suggest that a good object value for one dataset is a decent admissible law for the rest of the tissues or load paths. Constitutive artificial neural networks possess both flexible approximation properties and properties of objectivity, symmetry, and convexity, which have been extended up to brain applications and the applications to skin (Linka et al., 2021; Linka et al., 2023a; 2023b; Linka & Kuhl, 2023). They provide helpful comparisons to SR, but will not equal new independent measurements because they are based on a smaller number of original specimens within the holding region, which results in a denser sample. Generally, physics-informed networks embed governing equations into training goals, but synthetic training targets or interpolation, which rely on the governing equations, are not of the same epistemic nature as physical observation (Raissi et al., 2019). The algorithm in the original SR archive relied on an explicitly known energy-generating mechanism, designed some noise, and formed smoothing networks during training. The analytical independent synthetic holdout was produced by the synthetic process instead of a trained ANN. This is a valuable internal consistency test, not human-tissue validation. The only consequence of this is that the source coefficients that are fitted must not be imported numerically into the artery benchmark, where the stress definitions, scales and loading paths are different.

## 2.4. Robust mechanics, support functions, and validated optimization

While the robust convex optimization framework seems to offer a natural language for uncertain admissible parameters, an image of a material constitutive set under the energy functional of the structure is meaningful only when its evaluation is done (Bertsimas et al., 2011; Ben-Tal & Nemirovski, 1998). Lone et al. (2026) use the CSM formulation exploiting energy-affine dependence, which expresses uncertainty of a trial state by using a support function of a support polytope of the parameter space. The related numerical problems are tractable by convex modelling systems and conic solvers (Diamond & Boyd, 2016; Goulart & Chen, 2026). The critical evaluation of the present work with respect to the literature is given in Table 1. Moreover, the flowchart is shown in Figure 1.

Table 1. Critical position of the present study relative to established literature.

| Research stream | Representative verified studies | Contribution relevant here | Remaining gap in the present benchmark |
| --- | --- | --- | --- |
| Classical and mathematical elasticity | Ogden; Ball; Ciarlet | Finite strain, material admissibility, existence | Neither fitting nor polyconvexity alone proves structural predictivity |
| Arterial constitutive mechanics | Holzapfel, Gasser, Ogden; Humphrey | Fibre architecture, anisotropy and pressure loading | Symmetric families may be indistinguishable to particular tests |
| Multiaxial experimentation | Sacks; Vande Geest and co-workers | Test-path design and shear-sensitive observables | Synthetic normal-only data do not constrain antisymmetric fibre stiffness |
| SR and constitutive learning | Schmidt; Flaschel; Linka and co-workers | Interpretable constitutive expression discovery | Fit ranking does not imply cross-protocol admissibility |
| Robust optimisation and CSM | Ben-Tal; Bertsimas; Lone and co-workers | Parametric uncertainty propagated to structure | New non-polynomial terms require defensible support and integration |
| Verified computation | Johansson; Parrilo; Lasserre; Goulart | Interval enclosures and dual optimisation | A new global lower certificate remains absent |

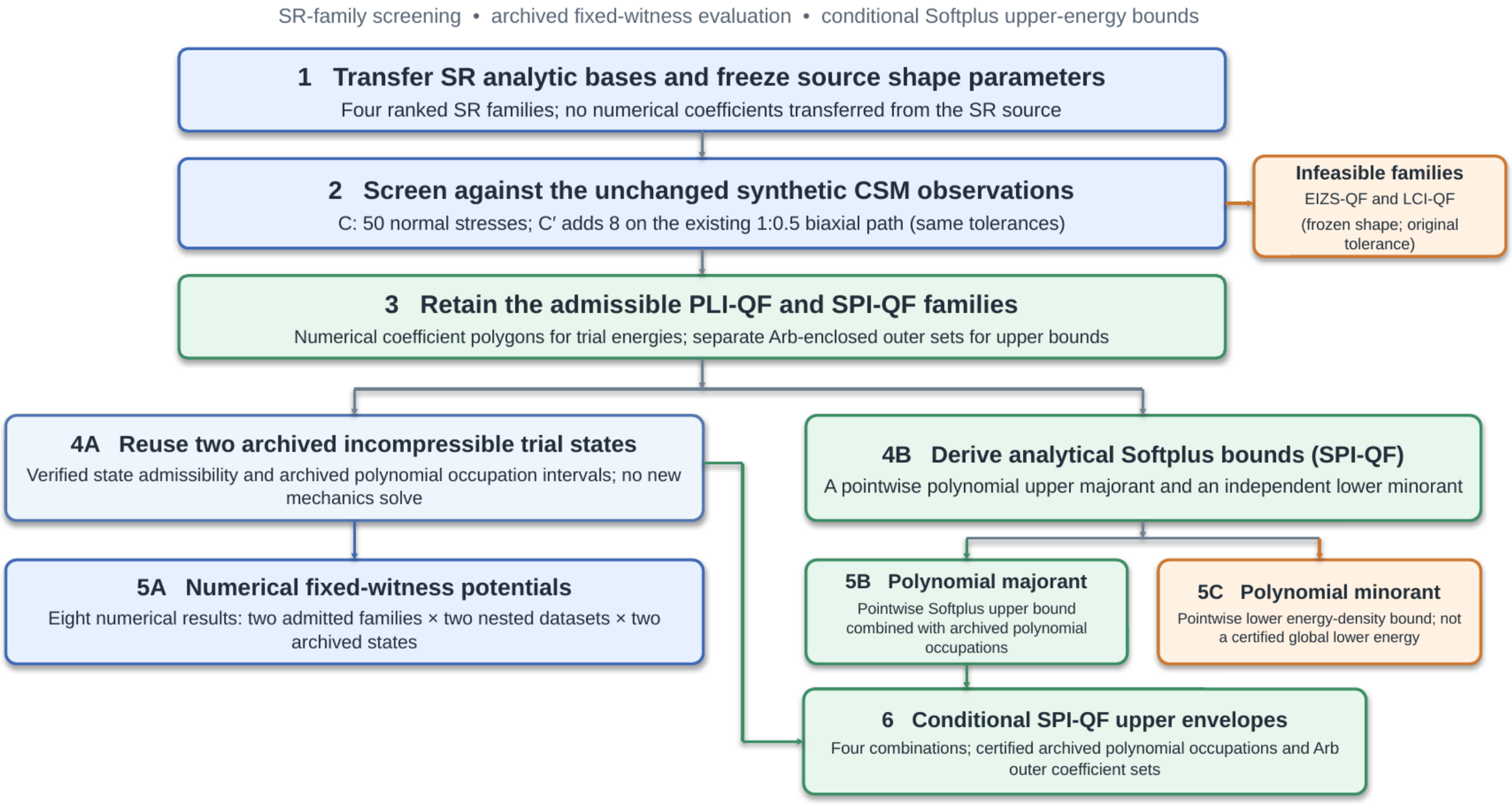

Figure 1. Implemented Bio-CSM flowchart: Constitutive-family admissibility screening, numerical fixed-witness energy evaluation, analytical Softplus polynomial bounds, and archive-conditional upper-energy envelopes.

The determination of an exact energy certificate is not possible for numerical conic optimization only. Other rounding and truncation errors, represented here by Arb, are usually needed for verified integration and dual checks (Johansson, 2017). However, there are polynomial positivity methods and moment-semidefinite methods that are constructive but require significant computation for lower certificates. For the lower certificates, Lasserre (2001) and Parrilo (2003) gave us some lower certificate methods that are constructive and computationally expensive. It is the result of these works that gives reason for the separate treatment below of (i) numerical optimization, (ii) an upper enclosure (conditional/archival) function only on the basis of the initial and final lower enclosure boundary element, and (iii) a lower-energy statement verified globally. Only the first two are available for the new family of Softplus.

## 3. Geometry, material kinematics, and benchmark data

### 3.1. Fixed arterial-tube benchmark

The act of referring to a domain in which a function is defined is known as the reference domain; it is a cylindrical wall, with radius and circumferential angle as well as the axial coordinate domain. The original benchmark is: inwardly 8 mm, outwardly 10 mm, height 10 mm; the end faces are held and subjected to combined extension of 2 mm towards each other and a relative rotation of $\pi/3$. The pressure is 6.6661 kPa. Each transferred candidate has these dimensions and load controls applied, and the geometry is not readjusted to accept the model:

$$\Omega_0 = \{(R, \Theta, Z): 8 < R < 10,\ 0 \leq \Theta < 2\pi,\ 0 < Z < 10\}\ \text{mm} \tag{1}$$

A deformation $\boldsymbol{\chi}$ has gradient $\mathbf{F}$, right Cauchy–Green tensor $\mathbf{C}$, and Jacobian $J$. Incompressibility is an admissibility constraint rather than a penalty approximation for the established trial states.

$$\mathbf{F} = \nabla_X \boldsymbol{\chi}, \quad \mathbf{C} = \mathbf{F}^T \mathbf{F}, \quad J = \det \mathbf{F} = 1, \tag{2}$$

$$I_1 = \text{tr}\mathbf{C} = |\mathbf{F}|^2, \qquad I_2 = |\text{cof}\mathbf{F}|^2. \tag{3}$$

The two helical reference fiber directions are $+45^\circ$ and $-45^\circ$ to the hoop-axial frame; the square-stretch invariants of the two families of reference fibers are different in the presence of shear coupling.

$$\mathbf{M}_{4,6} = (0, \pm 1, 1)^T / \sqrt{2}, \qquad E_a = \mathbf{M}_a^T \mathbf{C} \mathbf{M}_a \quad (a = 4,6) \tag{4}$$

The deformations allowed are: injective, incompressible, and compatible with the rigid end data. We retain the gradient-domain caps and trial-state verification of the original CSM analysis, rather than claiming a new full finite-element equilibrium solve.

### 3.2. Synthetic observations and stress definitions

The main data set is $D_C$ comprising 50 normal Cauchy stresses and five different planar-biaxial loading ratios. After one additional off-axis path, $D_{C'}$ is changed to an augmented form that includes 58 normal stresses, not in-plane shear experiments. Therefore, the extra observations can constrain the allowed coefficient polygon without covering all of the possible (anisotropic) directions.

$$\mathbf{F}_{\text{biax}} = \begin{bmatrix} (\lambda_\Theta \lambda_Z)^{-1} & 0 & 0 \\ 0 & \lambda_\Theta & 0 \\ 0 & 0 & \lambda_Z \end{bmatrix}. \tag{5}$$

When incompressibility pressure is removed by applying the radial stress-free condition, the resulting stress vector is observable. This is important: Making a direct regression of a first

Piola-Kirchoff stress component on a Cauchy observation would result in the wrong admissible set.

$$\mathbf{P} = \frac{\partial W}{\partial \mathbf{F}} - q\mathbf{F}^{-T}, \qquad \boldsymbol{\sigma} = \mathbf{P}\mathbf{F}^{T} \quad (J = 1), \tag{6}$$

$$\sigma_{\Theta\Theta} = \sigma_{\Theta\Theta}^{e} - \sigma_{RR}^{e}, \qquad \sigma_{ZZ} = \sigma_{ZZ}^{e} - \sigma_{RR}^{e}. \tag{7}$$

The archive’s component-wise observational tolerance is 5% of the magnitude of each stress plus 0.5 kPa. This scale is reproduced exactly for the transfer screens, and the results are labelled synthetic. The tolerance of additivity is 0.0005MPa for $y_i$ represented in MPa.

$$\varepsilon_i = 0.05|y_i| + 0.0005 \text{ MPa}, \qquad i = 1, \ldots, N_D. \tag{8}$$

### 3.3. Provenance-preserving treatment of ANN-densified data

The analytical generator generates clean stresses for the passed-in SR source. In the development protocol, synthetic noise is added, and smoothing networks create denser representations of their training. Independent holdout points were not passed to the ANN interpolation operator or stopping criterion; this was done with a previous train-only interpolation correction. The analytical 36-point-per-branch synthetic holdout yielded relative $L_2$ errors of 2.11% (fibre-aligned uniaxial), 1.39% (biaxial $P_{11}$) and 3.69% (biaxial $P_{22}$) for the short diagnostic training budget. Those numbers are not constraints to be imposed when solving the CSM problem, independently of the selected substitute; they are merely evaluation parameters for the surrogate.

We make a distinction between three separate concepts that often are confused in data-driven mechanics, namely: a synthesized truth that is based on a presumed law, an observation with stated uncertainty, and an interpolant derived from an ANN with a dependency on the data. The second only provides the CSM observation slabs to this benchmark. This is a conservative approach to prevent over-inflated apparent sample sizes.

## 4. SR families, two-fibre transfer, and constitutive restrictions

### 4.1. Separation of source discovery from destination calibration

Let $x = I_1 - 3$. There may be an SR source candidate whose one-fibre energy is $\widetilde{W}^{\mathrm{SR}} = \tilde{\alpha} g(x) + \tilde{\beta} r_4^2$. Its initial coefficients and the normalization of the inputs are from that original generator, not the numerical values of $\tilde{\alpha}, \tilde{\beta}$, but the analytic basis $g$. The target tissue type is two fibres, extension, non-negative coefficients, tension-only fibre response.

$$W_\theta(\mathbf{F}) = \alpha\, g_\kappa(I_1 - 3) + \frac{\beta}{2} \sum_{a \in \{4,6\}} \langle E_a - 1 \rangle_+^2, \tag{9}$$

$$\theta = (\alpha, \beta)^T \in \mathbb{R}_{\geq 0}^2, \qquad \langle t \rangle_+ = \max\{t, 0\}. \tag{10}$$

The reference state has $W(\mathbf{I}) = 0$; fibres carry no force at the reference; the remaining isotropic spherical stress is cancelled by the Lagrange multiplier enforcing $J = 1$. For each selected convex, non-decreasing isotropic $g$ over the isochoric domain $x \geq 0$, the composition $g(|\mathbf{F}|^2 - 3)$ is convex in $\mathbf{F}$, and each tension-only fibre term is convex in $\mathbf{F}$. This furnishes an adequate convexity/polyconvexity construction of the restricted stored energy representation (Ball, 1976; Holzapfel et al., 2004; Linka & Kuhl, 2023).

## 4.2. Four candidates actually selected from the SR ranking

The following four families were chosen from the rank-ordered list provided, not as a post hoc set of families. The uncertainty is kept energy-affine, i.e., $\alpha, \beta$ are fixed where relevant to the original fitted shape (parameter $\kappa$ is fixed).

$$g_{\mathrm{PLI}}(x) = \frac{x}{2}, \tag{11}$$

$$g_{\mathrm{SPI}}(x) = \log(1 + \exp(\kappa x)) - \log 2, \tag{12}$$

$$g_{\mathrm{EIZS}}(x) = \exp(\kappa x) - 1 - \kappa x, \tag{13}$$

$$g_{\mathrm{LCI}}(x) = \log\cosh(\kappa x). \tag{14}$$

Table 2. Model families and results of the unchanged-tolerance admission screen. Infeasibility is specific to this synthetic test protocol and restricted parameterization.

| SR family | Original SR rank | Qualitative basis | New relative to CSM seven-term library? | Transfer result at original tolerance |
|---|---|---|---|---|
| PLI-QF | 2 | Linear isotropic + quadratic two-fibre extension | No | Admissible on $C, C'$ |
| SPI-QF | 3 | Softplus isotropic + quadratic two-fibre extension | **Yes** | Admissible on $C, C'$ |

| SR family | Original SR rank | Qualitative basis | New relative to CSM seven-term library? | Transfer result at original tolerance |
| --- | --- | --- | --- | --- |
| EIZS-QF | 4 | Exponential zero-slope isotropic term | Yes | **Infeasible** on $C, C'$ |
| LCI-QF | 5 | Log-cosh isotropic term | Yes | **Infeasible** on $C, C'$ |

Table 2 shows the model families and admission screen (unchanged tolerance) results. Reference-normalized isotropic basis responses are plotted in Figure 2. The numbers of function families, and not the dimensional energies fitted independently, are compared. High strain stress predictions, which one might presume are closer to the reference state, do not necessarily imply apparent closeness to the reference state. Furthermore, the original SR fit-objective values (provided in the source archive) are shown in Figure 3. The scores were calculated using the source protocol and should not be taken as validation scores for the separate synthetic artery challenge. The fitted Softplus shape is $\kappa = 0.46035$. PLI-QF can be represented using pre-existing $\Psi_1$ and $\Psi_5$ from the CSM basis; it serves as a continuity comparator rather than a distinct discovery. The most important methodological transfer is that of SPI-QF with its Softplus basis, which is not a finite linear combination of the seven polynomial terms. Other candidate source shape values are kept as negative or large signed source shapes and are not re-optimized to accept the destination at the screening.

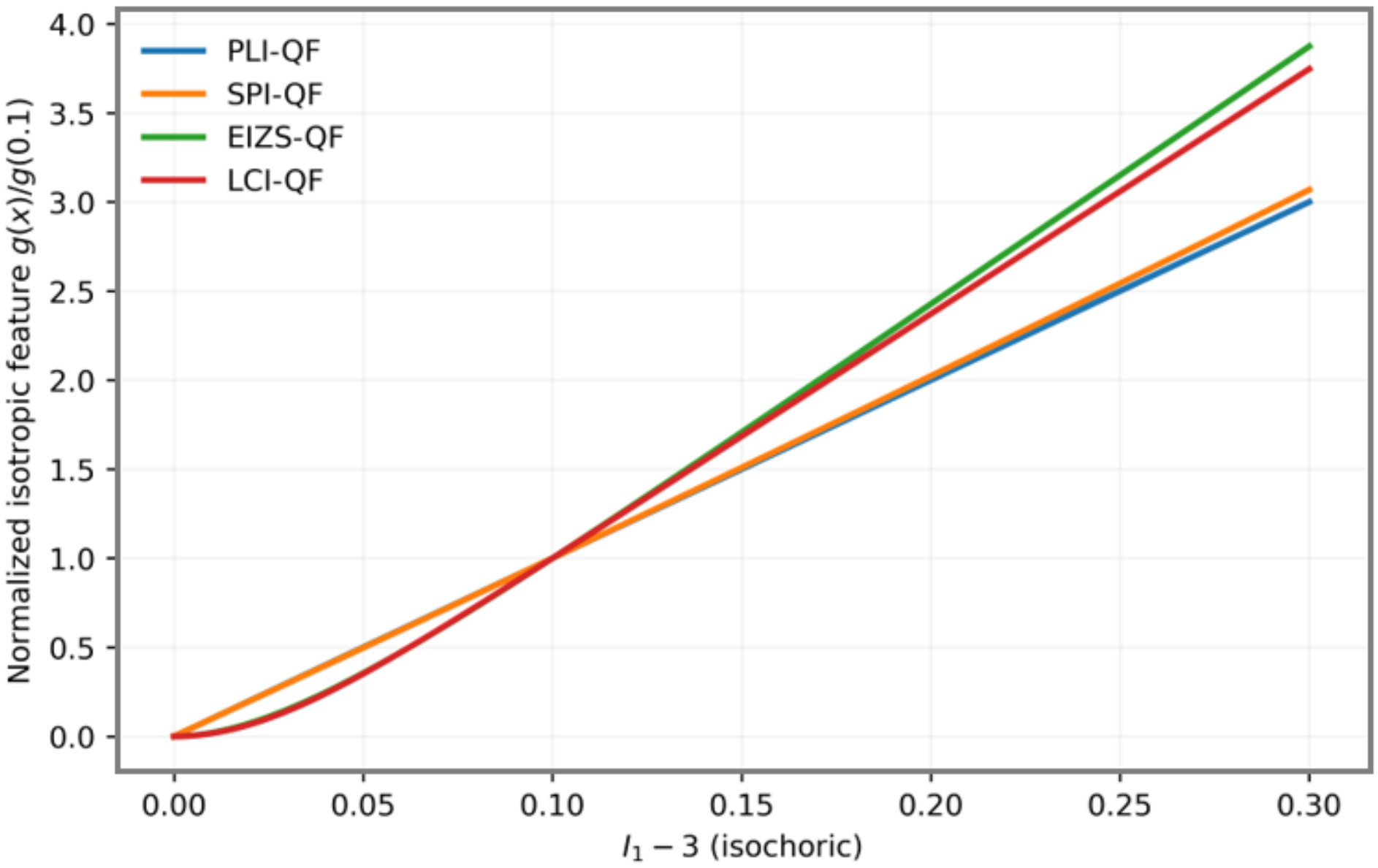

Figure 2. Reference-normalized isotropic basis responses.

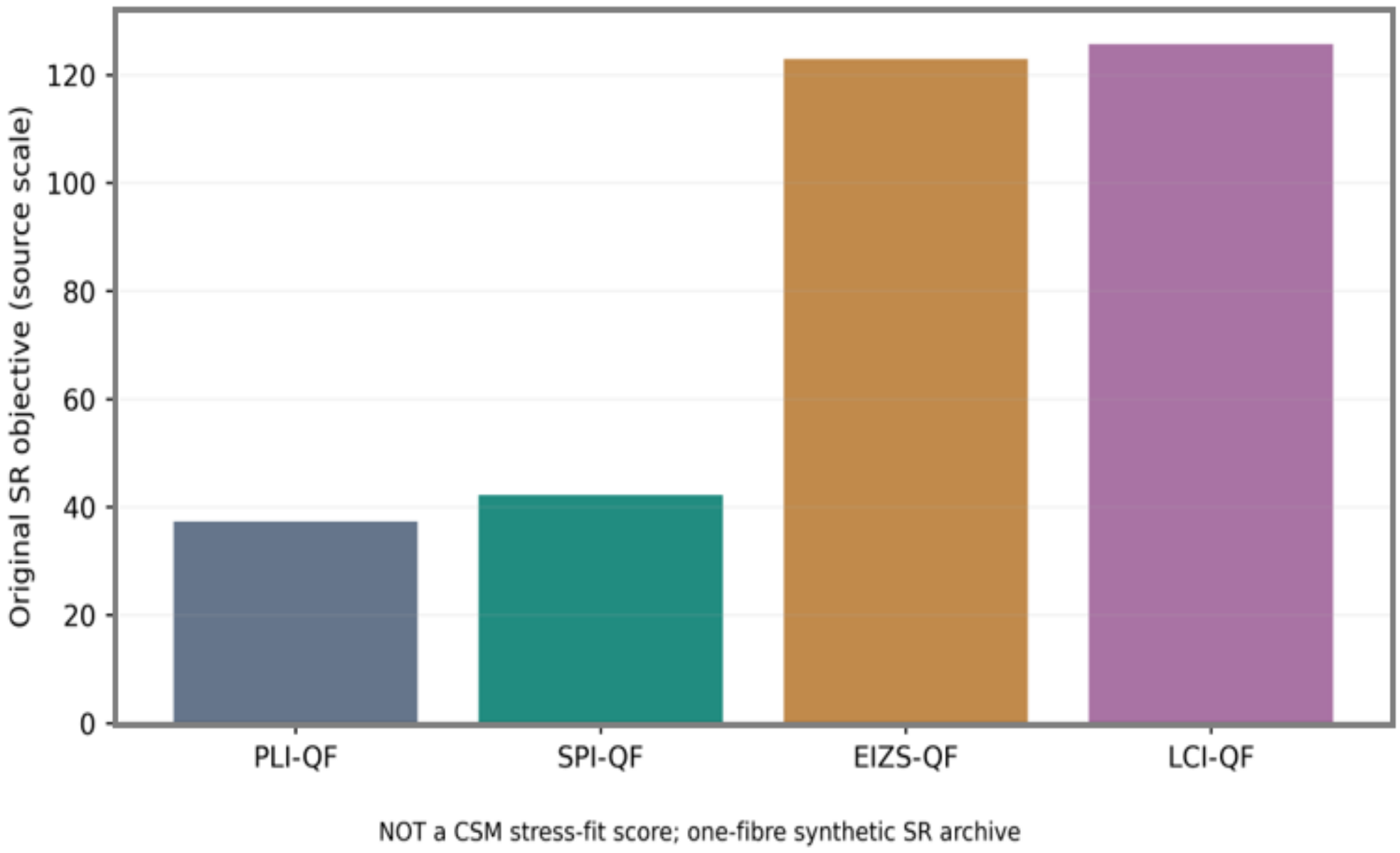

Figure 3. Original SR fit-objective values as reported by the supplied source archive.

### 4.3. First Piola-Kirchhoff stress and independent tangent differentiation

If $r_a = \langle E_a - 1 \rangle_+$, then differentiating with respect to $\mathbf{F}$ gives the elastic term of the first Piola-Kirchhoff stress. We also have $-q\mathbf{F}^{-T}$ additional to the incompressible stress, and this is also a part of the total stress. Note that $g'$ is the gradient of the scalar function which gives the frozen shape.

$$\mathbf{P}^e = 2\alpha g'_\kappa(x)\mathbf{F} + 2\beta \sum_a r_a \, (\mathbf{F}\mathbf{M}_a) \otimes \mathbf{M}_a, \tag{15}$$

$$g'_{\mathrm{SPI}}(x) = \kappa s(\kappa x), \qquad g''_{\mathrm{SPI}}(x) = \kappa^2 s(\kappa x)[1 - s(\kappa x)]. \tag{16}$$

At $E_a = 1$, the fibre term is $C^1$ but not globally $C^2$. Therefore, the following relation for the tangent is assumed when both the fibre branches are fixed active fibre. It is important for reproducible derivative testing and Newton-like solvers.

$$\mathbb{A}[\mathbf{H}] = 2\alpha[g'\mathbf{H} + 2g''(\mathbf{F}:\mathbf{H})\mathbf{F}] + \sum_a 2\,\beta[2(\mathbf{v}_a \cdot \mathbf{H}\mathbf{M}_a)\mathbf{v}_a + r_a\mathbf{H}\mathbf{M}_a] \otimes \mathbf{M}_a, \tag{17}$$

The implementation tested tangent action using finite differences on some isochoric states off switching surfaces and tested large symmetry. The largest relative discrepancy in tangent action reported (i.e., the worst-case scenario) is less than $3.7 \times 10^{-11}$, while the discrepancies in major symmetry are of the order $10^{-17}$. These checks inform about algebraic consistency.

# 5. Data-admissible constitutive-sets and model-screening results

## 5.1. A fixed-shape affine observation operator

For $D \in \{C, C'\}$, fixing the strain path and $\kappa$ makes each normal stress a linear function of $\boldsymbol{\theta} = (\alpha, \beta)^T$. The observation matrix $A_D$ has two columns. The set $\Theta_D$ is made up of all of the original tolerances, non-negativity tolerances, and no ad-hoc tolerance expansion.

$$\hat{\mathbf{y}}(\theta) = A_D \boldsymbol{\theta}, \qquad A_D \in \mathbb{R}^{N_D \times 2}, \quad N_C = 50,\ N_{C'} = 58, \tag{18}$$

$$\Theta_D = \{\theta \geq 0 : |A_D \theta - \mathbf{y}_D| \leq \boldsymbol{\varepsilon}_D \text{ componentwise}\}. \tag{19}$$

A good practical test is non-emptiness, which is tested by linear programming. The accepted observation uncertainty is not fixed to redeem the failed transfer, but rather it will be diagnosed as a failure. A diagnostic minimum uniform tolerance multiplier $s_{\min}$ documents the distance of the rejected family, but does not multiply it.

$$s_{\min}(D) = \inf\{s \geq 0 : \exists \theta \geq 0,\ |A_D \boldsymbol{\theta} - \mathbf{y}_D| \leq s \boldsymbol{\varepsilon}_D\}. \tag{20}$$

## 5.2. Numerical acceptance and rejection

The original synthetic stress tolerances, along with their feasibility, are included in Table 3. Values $\mathrm{s}_{\min} > 1$ show the relaxation factor that would be required for an otherwise infeasible family. Furthermore, as can be seen in Figure 4, SR-ranked families tolerate the feasibility gate at the unchanged CSM level. To prevent the "selection-only" option, rejected models are also listed to show the viewer. The two rejected candidates are not generally inconsistent with the impossibility of the data of the selected low-dimensional coefficient class and the synthetic slabs for the observation windows, frozen data of the source shape. One key point is that the destination-CSM status can be infeasible while the source-SR is excellent or acceptable. There is already additional evidence for the transfer problem other than the source ranking (Flaschel et al., 2021; Linka et al., 2023a).

Table 3. Feasibility under the original synthetic stress tolerances

| **Family** | $\Theta_C \neq \emptyset$ | $\Theta_{C'} \neq \emptyset$ | $s_{\min}(C)$ | $s_{\min}(C')$ |
| --- | --- | --- | --- | --- |
| PLI-QF | Yes | Yes | 0.563854 | 0.861919 |
| SPI-QF | Yes | Yes | 0.400317 | 0.627816 |
| EIZS-QF | No | No | 5.360555 | 5.427949 |

| **Family** | $\Theta_C \neq \emptyset$ | $\Theta_{C'} \neq \emptyset$ | $s_{\min}(C)$ | $s_{\min}(C')$ |
| --- | --- | --- | --- | --- |
| LCI-QF | No | No | 5.360555 | 5.427949 |

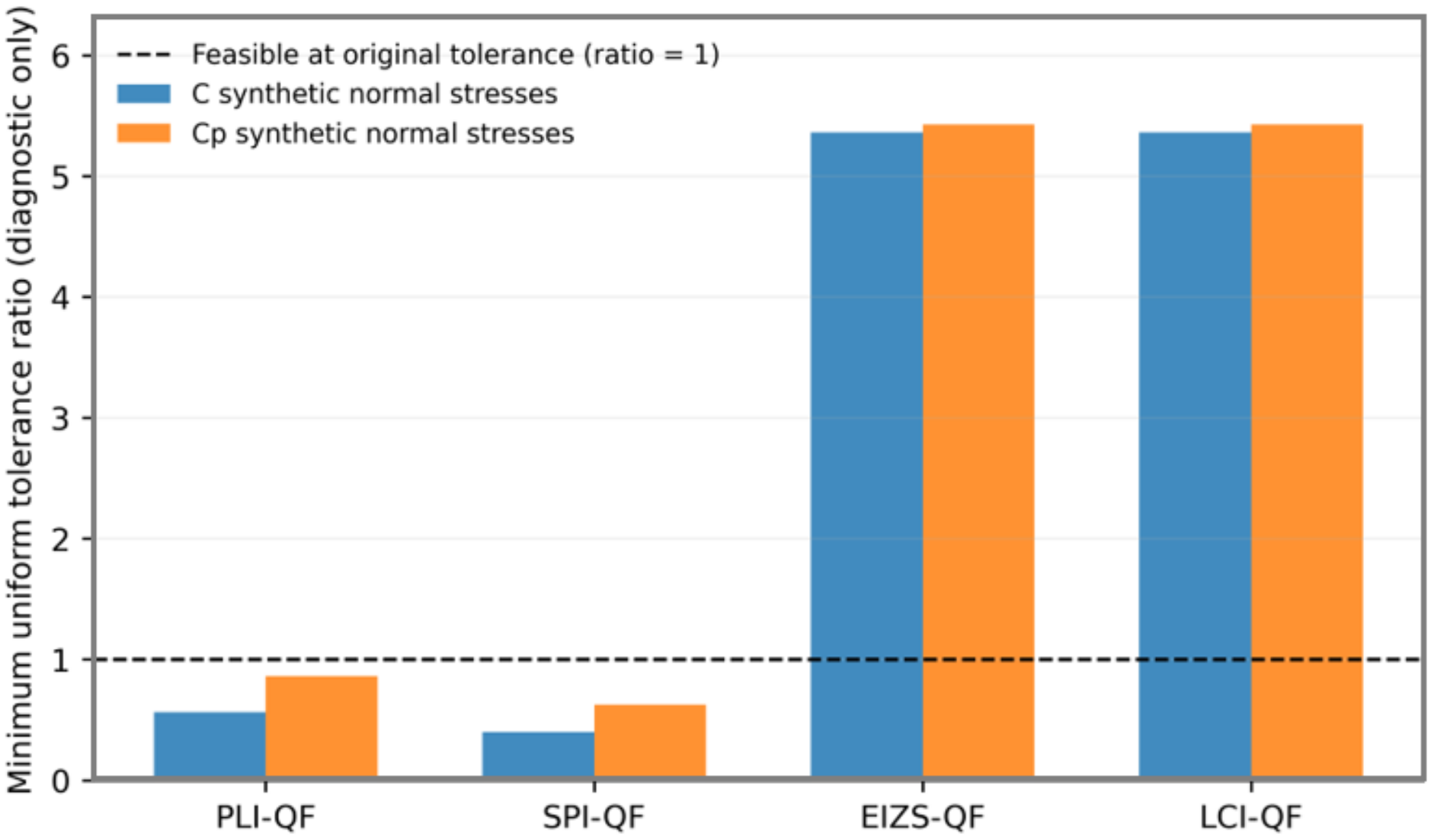

Figure 4. Feasibility gate for the four SR-ranked families at unchanged CSM tolerances.

## 5.3. Parameter polygons and sensitivity

Table 4 collected the coefficient values in the extremal sets of synthetic data within the parameter polytopes. Extrema may not necessarily take place at the same vertex. Further, the two coefficient points of PLI-QF are shown in Figure 5 before and after the additional synthetic stretch-ratio observations. This family remains within the original CSM polynomial span and is included as an internal transfer comparator. Moreover, the admissible coefficients polygons are displayed for the case of SPI-QF in Figure 6. The non-polynomial isotropic shape is frozen at its source-SR value; all displayed coefficient bounds follow from destination-CSM synthetic stresses. The enhanced synthetic observations reduce the polygons that are feasible. However, the range of individual coefficients is basis dependent: The sensitivity of contraction does not mean that the width of the polygon is a confidence interval, which is a statistical condition, nor is a smaller range of individual coefficients a quantified gain of a specific structural QoI. In Section 8, we represent such relationships more explicitly by relying on the weighted sensitivity directions as well as fixed energy ranges of witnesses.

Table 4. Extremal admissible coefficient values (MPa) in the synthetic-data parameter polytopes.

| **Family** | **Dataset** | $\alpha_{\min}$ | $\alpha_{\max}$ | $\beta_{\min}$ | $\beta_{\max}$ |
| --- | --- | --- | --- | --- | --- |
| PLI-QF | $C$ | 0.225695 | 0.320618 | 0.056976 | 0.157895 |

| Family | Dataset | $\alpha_{\min}$ | $\alpha_{\max}$ | $\beta_{\min}$ | $\beta_{\max}$ |
|---|---|---|---|---|---|
| PLI-QF | $C'$ | 0.225695 | 0.255622 | 0.131635 | 0.157895 |
| SPI-QF | $C$ | 0.493628 | 0.703316 | 0.046065 | 0.154726 |
| SPI-QF | $C'$ | 0.506675 | 0.638732 | 0.086260 | 0.143720 |

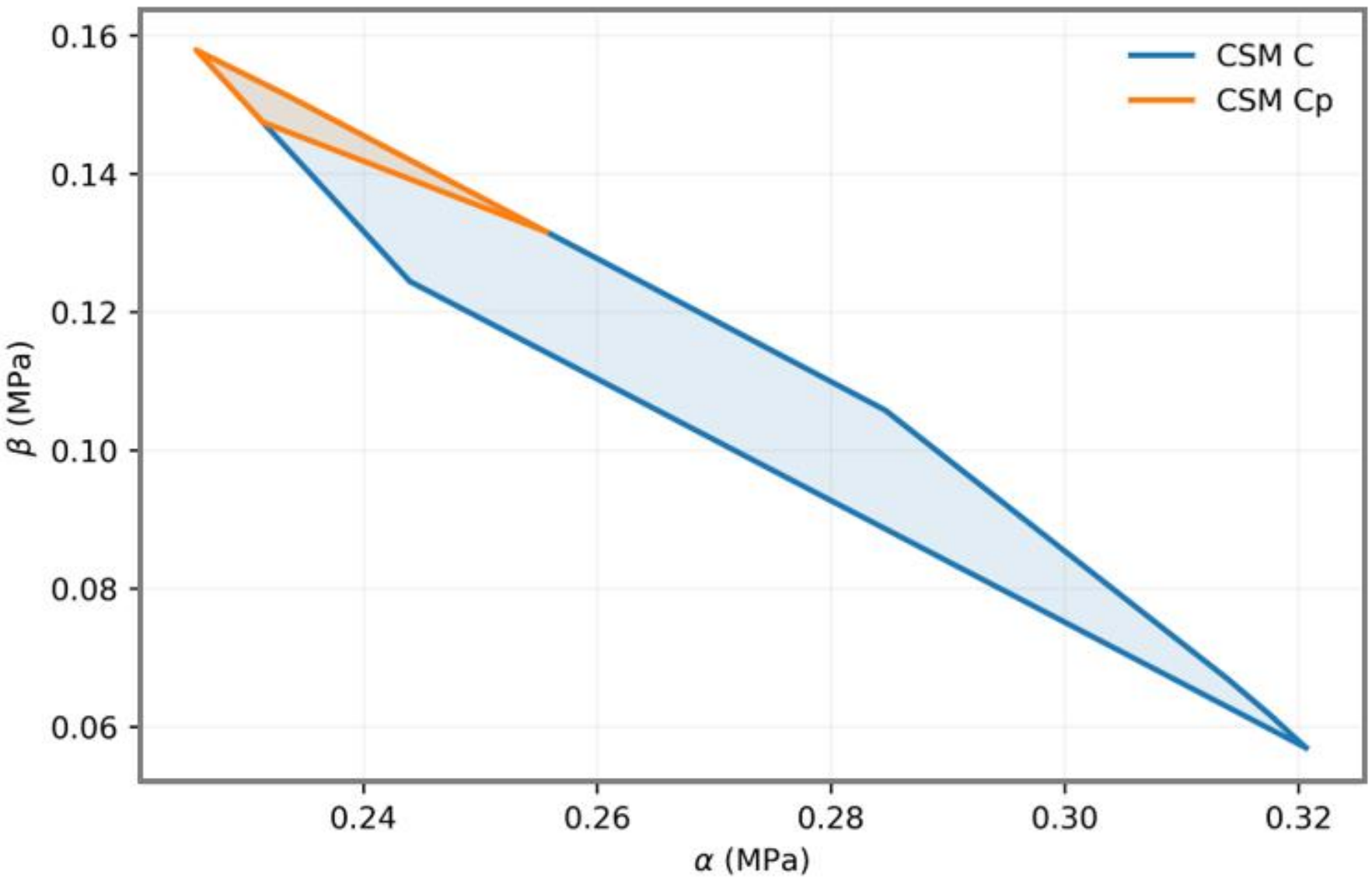

Figure 5. PLI-QF two-coefficient polygons before and after the additional synthetic stretch-ratio observations.

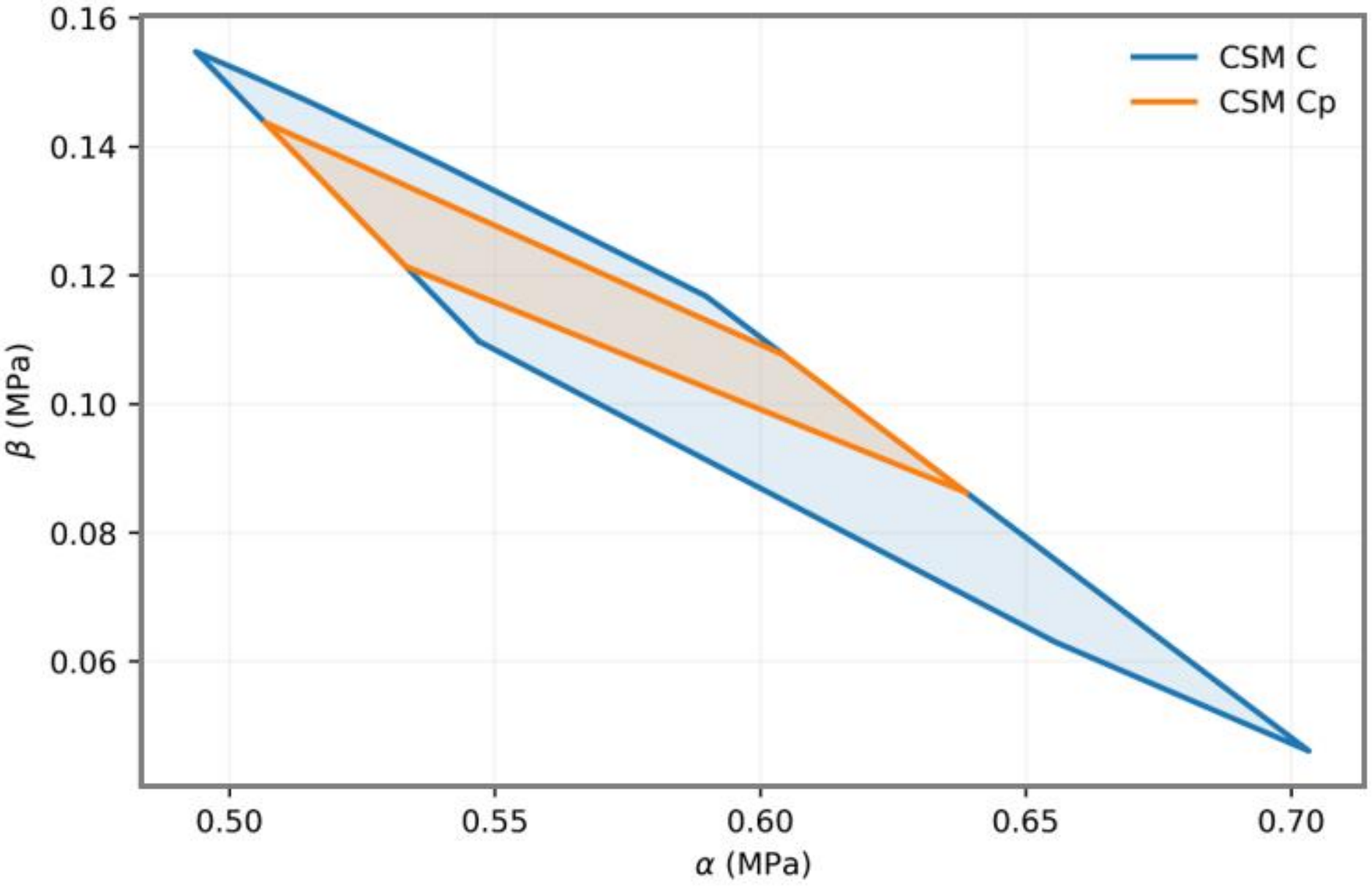

Figure 6. SPI-QF admissible coefficient polygons.

# 6. Fixed-witness robust potentials and occupation measures

## 6.1. Robust structural objective and occupation

The total potential has the stored energy and the work of internal pressure for the material parameter $\theta$ and admissible deformation $\boldsymbol{\chi}$. Priority is given to the CSM quantity, not to the minimum at the worst pointwise selected material (Lone et al., 2026).

$$\Pi(\boldsymbol{\chi};\theta) = \int_{\Omega_0} W_\theta\,(\nabla\boldsymbol{\chi})\,dV - pV_{\text{cav}}(\boldsymbol{\chi}), \tag{21}$$

$$\mathcal{W}(\Theta_D) = \sup_{\theta\in\Theta_D}\inf_{\boldsymbol{\chi}\in\mathcal{V}} \Pi(\boldsymbol{\chi};\theta). \tag{22}$$

Let $W_\theta$ be linear in the uncertain coefficients and assume an occupation vector is defined with integration of the basis energies over one of the kinematically admissible states. The state that is worst case for the material is then the material's support minus the pressure work.

$$\mathbf{m}_g(\boldsymbol{\chi}) = \int_{\Omega_0} \left( g_\kappa(I_1 - 3), \frac{1}{2}\sum_a r_a^2 \right)^T dV, \tag{23}$$

$$\sup_{\theta\in\Theta_D} \Pi(\bar{\chi};\theta) = \sigma_{\Theta_D}\left(\mathbf{m}_g(\bar{\chi})\right) - pV_{\text{cav}}(\bar{\chi}). \tag{24}$$

Thus, using weak minimax reasoning gives a valid robust upper bound for any certified admissible state $\bar{\chi}$, simply by taking the supremum of the potential over $\Theta_D$. The state for the test does not have to be a new converged mechanical equilibrium. It's important to note the difference between the state-based bound and the Global lower certificate.

$$\mathcal{W}(\Theta_D) \leq \sup_{\theta\in\Theta_D} \Pi(\bar{\chi};\theta) \quad \text{for any } \bar{\chi}\in\mathcal{V}. \tag{25}$$

Because $\Theta_{C'} \subseteq \Theta_C$, the robust potential for a *fixed witness* cannot increase under the additional data. The differences between two different witnesses, however, change the deformation as well, and cannot isolate the value of the experiment.

$$\Theta_{C'} \subseteq \Theta_C \;\Rightarrow\; \sigma_{\Theta_{C'}}(\mathbf{m}) \leq \sigma_{\Theta_C}(\mathbf{m}). \tag{26}$$

## 6.2. Reused trial states and numerical potential matrix

The two proved to be incompressible generating-function states of the original CSM project are reused again. The new non-polynomial isotropic occupations are numerically integrated over their gradients; the coefficient support is then evaluated against the destination admissible sets. At this stage, no new direct interval certificate is available for the integral, as the matrix calculated is a fixed-witness diagnostic. Numerically evaluated robust trial-state potentials are given in Table 5. Entries are not any new certified global upper/lower energies. This does not include, in particular, cross-witness differences which can only be explained with information from the same dataset, and should not be called experimental information gain. Numeric robust trial potentials for the two admissible SR families are plotted in Figure 7, for the two stored witnesses. Vertical intra-witness comparison for data contraction interpretation; changes to the witness further affect the state of the structure. Furthermore, the constituted transfer and evidence workflow, from the original ranking of SRs to the constraints of physical and data evidence, to a fixed-witness CSM analysis, is illustrated in Figure 8. The categories of the terminal indicate differences in numerical diagnostics and optional conditional upper enclosure and missing lower certificates for global enclosure.

Table 5. Numerically evaluated robust trial-state potentials.

| Family | Dataset | Witness $C$ (N mm) | Witness $C'$ (N mm) |
|---|---|---|---|
| PLI-QF | $C$ | 253.529326 | 232.300153 |
| PLI-QF | $C'$ | 250.577494 | 232.300153 |
| SPI-QF | $C$ | 277.692329 | 248.608816 |
| SPI-QF | $C'$ | 276.999051 | 246.512143 |

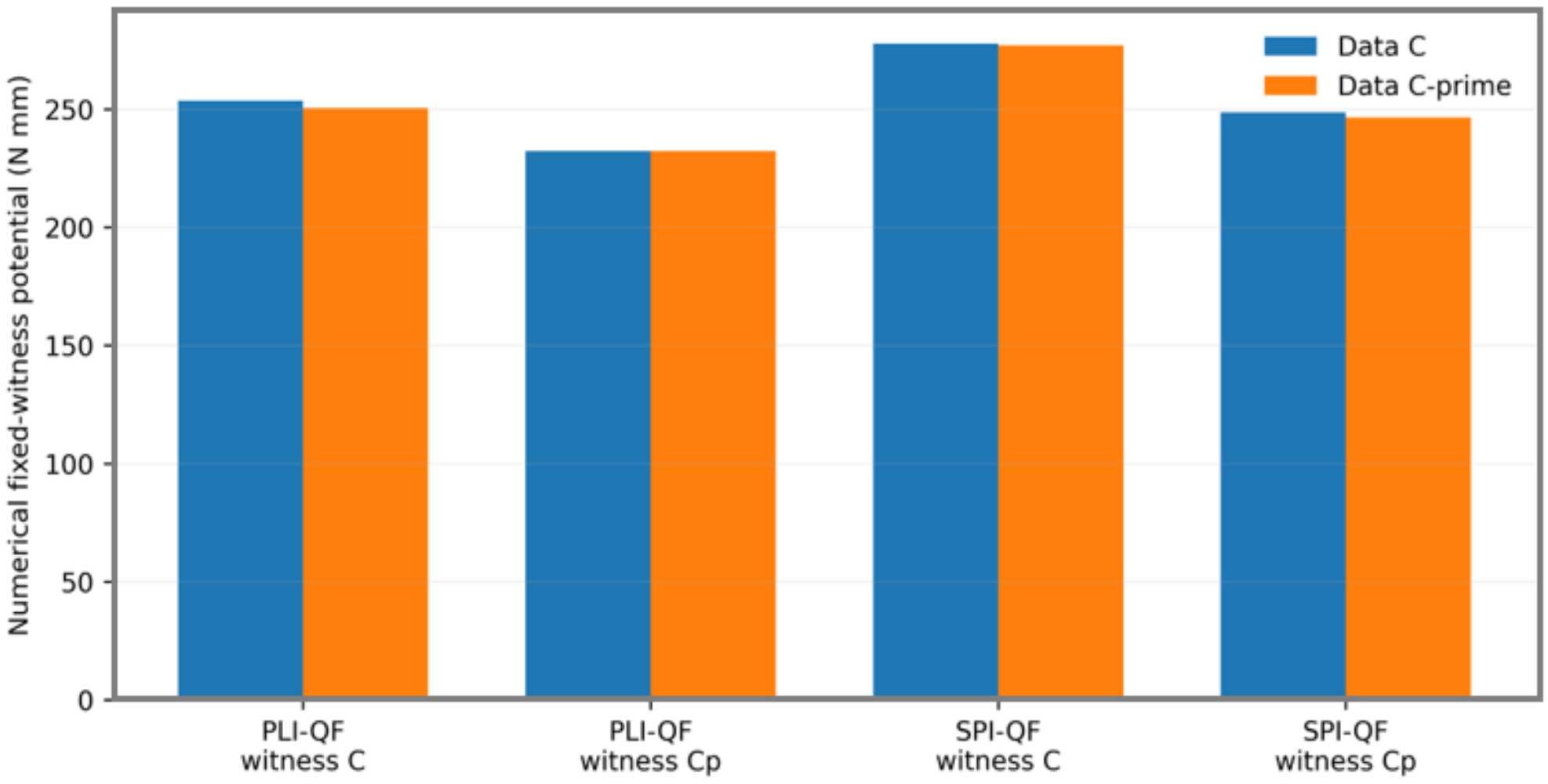

Figure 7. Numerical robust trial potentials for the two admissible SR families across the two archived witnesses.

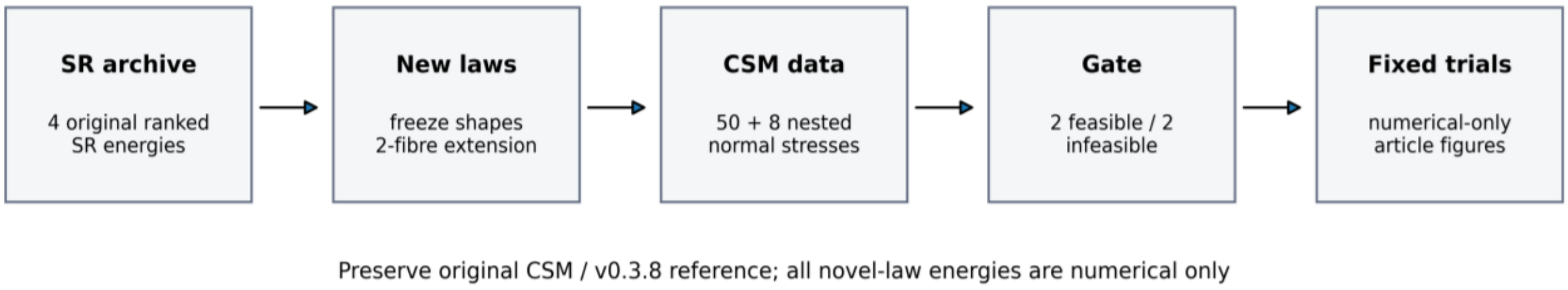

Figure 8. Constitutive transfer and evidence workflow, from original SR ranking through physical and data constraints to a fixed-witness CSM analysis.

## 7. An archive-conditional upper-energy envelope for Softplus

### 7.1. A globally valid scalar inequality

An important problem in implementing SPI-QF with the existing CSM seven-term occupation archive is that $g_\kappa$ is non-polynomial. Results are obtained, and this positive result is not because the original certified occupation vectors contained the term softplus integral. The normalized Softplus scalar function is defined for $x = I_1 - 3 \geq 0$ and $\kappa > 0$.

$$g_\kappa(x) = \log(1 + e^{\kappa x}) - \log 2, \quad x = I_1 - 3 \geq 0. \tag{27}$$

Its derivatives obey a simple curvature bound. Since $g'_\kappa(0) = \kappa/2$ and $0 \leq g''_\kappa(x) \leq \kappa^2/4$, Taylor’s integral remainder gives a lower tangent and a quadratic upper bound.

$$g_\kappa(0) = 0, \quad g'_\kappa(0) = \frac{\kappa}{2}, \quad 0 \leq g''_\kappa(x) \leq \frac{\kappa^2}{4}, \tag{28}$$

$$\frac{\kappa x}{2} \leq g_\kappa(x) \leq \frac{\kappa x}{2} + \frac{\kappa^2 x^2}{8}. \tag{29}$$

The upper inequality (29) turns into a polynomial majorant if the original CSM normalization is $\Psi_1 = x/2$ and $\Psi_3 = x^2/4$, respectively, which is the case for the CSM in the existing archive.

$$g_\kappa(x) \leq \kappa \Psi_1(\mathbf{F}) + \frac{\kappa^2}{2} \Psi_3(\mathbf{F}). \tag{30}$$

The same construction is responsible for a polynomial lower minorant that will be helpful once it comes to future lower certificates regarding technical feasibility. Importantly, it does not make the non-polynomial material old law. The stored energy and stress are still the same as in SPI-QF Softplus; only the energy estimate is capped in a different manner. The original illustrative analytical sandwich function $g_\kappa(x)$ for the fitted SR shape is shown in Figure 9. The upper and lower ones are not calibrated uncertainty bands or experimental confidence regions, but mathematically controllable scalar enclosures.

$$g_\kappa(x) \geq \kappa \Psi_1(\mathbf{F}). \tag{31}$$

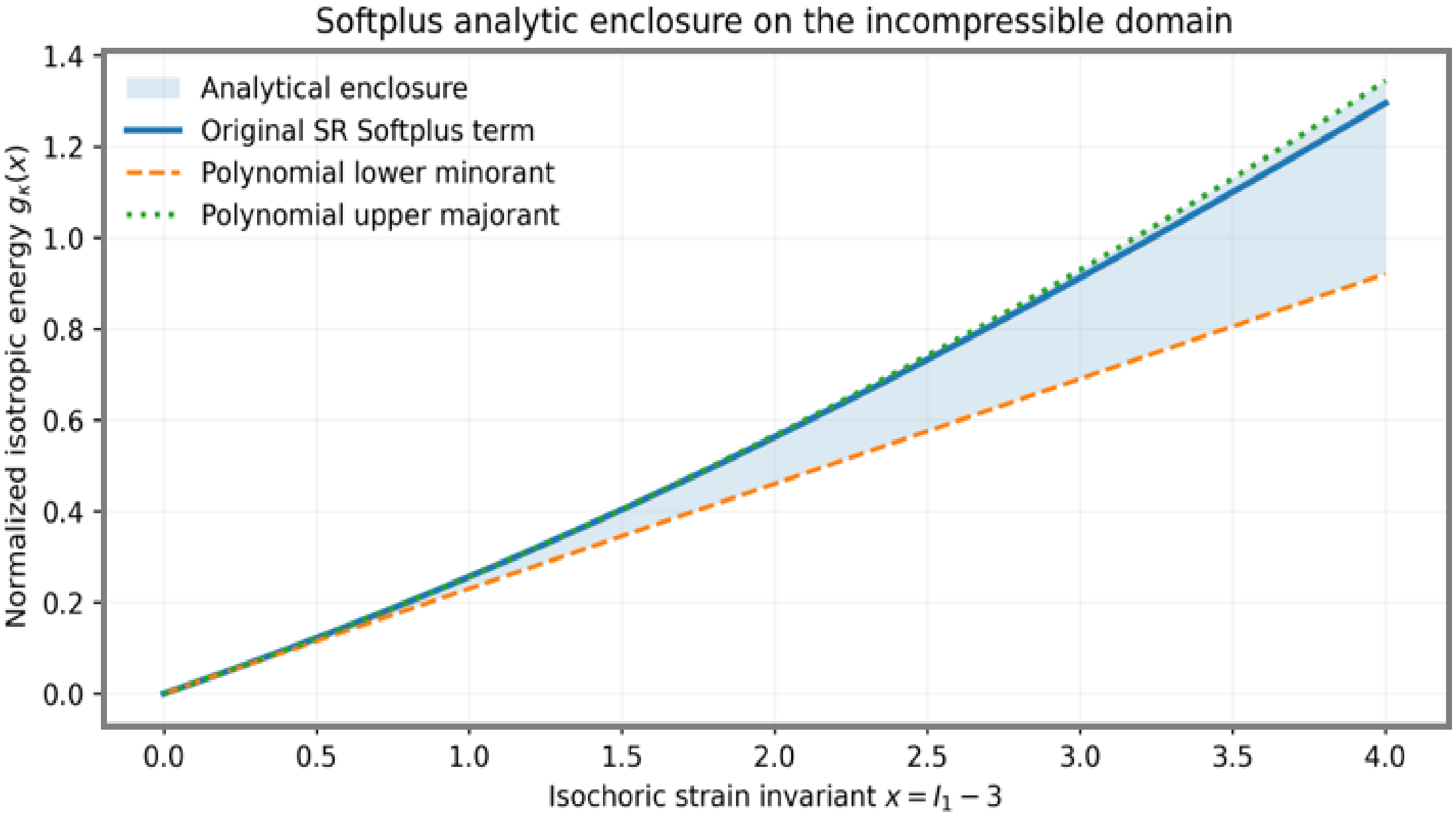

Figure 9. Original illustrative analytical sandwich for $\mathrm{g}_\kappa(\mathrm{x})$ at the fitted SR shape.

## 7.2. Conservative support over an outer parameter set

Let $m_1^+, m_3^+, m_5^+$ be upper enclosures of the corresponding archived occupation integrals of a given verified state, and $V_{\mathrm{cav}}^-$ its lower cavity-volume enclosure. Given a set of data rows that can be successfully used to construct an outer enclosure $\hat{\Theta}_D \supseteq \Theta_D$ of the two-dimensional admissible coefficient polygon, the following expression is a conservative bound on the robust potential given the verified old integral archive.

$$\int_{\Omega_0} g_\kappa(x)\, dV \leq \kappa m_1^+ + \frac{\kappa^2}{2} m_3^+, \tag{32}$$

$$U_D(\bar{\chi}) = \sup_{(\alpha,\beta)\in\hat{\Theta}_D} \left[ \alpha \left( \kappa m_1^+ + \frac{\kappa^2}{2} m_3^+ \right) + \beta m_5^+ \right] - p V_{\mathrm{cav}}^-. \tag{33}$$

Given that the objective is affine in the unknown parameters, its supremum on a compact polygon can take place at a vertex. The final result displayed is conservative using either rational-vertex enumeration or outward rounding. Alternatively, an exact feasible dual representation of the support, consistent data and enclosure of the occupation by the supports, can also be used (Ben-Tal & Nemirovski, 1998; Johansson, 2017).

$$\sigma_{\widehat{\Theta}_D}(\mathbf{m}) = \max_{\mathbf{v} \in \mathrm{vert}(\widehat{\Theta}_D)} \mathbf{v} \cdot \mathbf{m}. \tag{34}$$

## 7.3. Results

Numerical trial-state potentials and values for conservative archive-conditional upper envelopes were given in Table 6. The original CSM witness-state and verified polynomial-integral archive are required for validity, and no new direct validated Softplus integration was carried out. Furthermore, the behavior of the direct numerical trial-state calculation is fairly close to the analytic envelope for the four dataset/witness combinations displayed in Figure 10. The small difference is neither sufficient in itself to provide a new certificate of the lower energy of the entire world, but is also of computational significance. For all four cases, the numerical-to-envelope differences are less than 0.40 N mm. The structure of the upper construction, as a result, looks rather moderate for these particular states. Despite this, it is important to determine its scope: the polynomial occupation enclosures were claimed during the original CSM benchmark; the new Softplus use is another mathematical inequality and is an outward parameter-set construction. This gives an archive-conditional, not an independently computed, interval integral of the stored energy (Softplus) function.

The strongest of the two available witnesses gives an upper envelope of 248.816280 N.mm for $C$ and 246.724741 N.mm for $C'$. This is an upper bound for the robust energy under the assumed trial conditions; it is not a lower bound. Comparing the respective envelopes of these two best witnesses, it is not a guarantee of lower unknown actual robust energies, as a lack of debit may occur in either of their envelopes.

Table 6. Numerical trial-state potentials and conservative archive-conditional upper envelopes.

| Dataset / witness | Numerical SPI-QF (N mm) | Archive-conditional upper (N mm) | Envelope gap (N mm) |
| --- | --- | --- | --- |
| $C/C$ | 277.692329 | **278.077995** | 0.385666 |
| $C/C'$ | 248.608816 | **248.816280** | 0.207463 |
| $C'/C$ | 276.999051 | **277.394317** | 0.395266 |
| $C'/C'$ | 246.512143 | **246.724741** | 0.212598 |

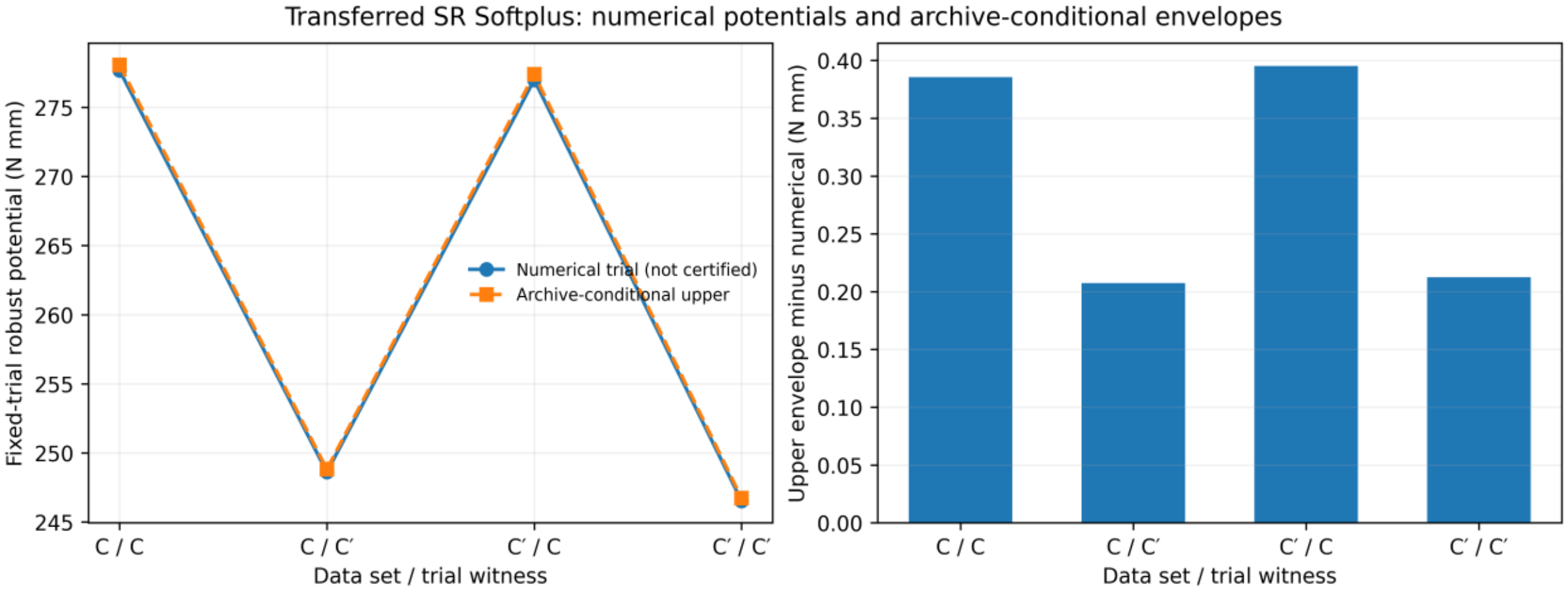

Figure 10. Analytic envelope tracks the direct numerical trial-state calculation closely across the four dataset/witness combinations.

## 8. Fiber-symmetry identifiability and torsional sensitivity

### 8.1. What normal biaxial stresses do not identify

In the base PLI-QF two fiber extension, the families of fibers at $+45^\circ$ and $-45^\circ$ are given an equal stiffness. Check if that is a postulate that can be felt by examining a judicious perturbation of the two coefficients, with the condition that their sum is kept non-negative.

$$W_\delta = a(I_1 - 3) + \left(\frac{b}{2} + \delta\right) r_4^2 + \left(\frac{b}{2} - \delta\right) r_6^2, \tag{35}$$

$$|\delta| \leq b/2, \qquad r_a = \langle E_a - 1 \rangle_+. \tag{36}$$

Along the so-called diagonal directions $\mathbf{F}$ in the hoop and axial directions, $C_{\Theta Z} = 0$, so $E_4 = E_6$. In the antisymmetric (transverse) direction, their derivative contributions to measured normal Cauchy stresses cancel. The resulting design matrix of the three nominal parameters $(a, b, \delta)$ for the prescribed loading paths (normal only) has rank two, whatever the number of repeated stretch ratios.

$$E_4 - E_6 = 2C_{\Theta Z}, \qquad C_{\Theta Z} = 0 \Rightarrow E_4 = E_6, \tag{37}$$

$$\frac{\partial(\sigma_{\Theta\Theta}, \sigma_{ZZ})}{\partial \delta} = 0 \quad \textit{for shear-free normal-biaxial stretches.} \tag{38}$$

Rank is based on the structure with respect to the given model and type of observation. It is more stringent than simply claiming that there is not enough in the normal tests about the noise.

There are fewer parameters in the term that are not measured by the tests, and noise reduction can't recover one for which there is no noise in the tests. The missing direction may be achieved with a shear reaction or an observable found from a torsion, the technique which was demonstrated only as a potential analytical sensitivity and was not measured experimentally (Sacks, 1999; Sacks & Sun, 2003).

## 8.2. Separation of fibers by twisting trial state

In a twist-bearing deformation, generally both fiber invariants are not equal and $C_{\Theta Z}$ is not equal to zero. The energy perturbation is an affine function of $\delta$ at a fixed trial deformation.

$$\Delta\Pi_{\text{trial}} = \delta \int_{\Omega_0} (r_4^2 - r_6^2) \, dV. \tag{39}$$

The archived-state diagnostic evaluated $\int_{\Omega} (r_4^2 - r_6^2) \, dV = 1224.6131663 \text{ mm}^3$ for witness $C$ and $1394.9777474 \text{ mm}^3$ for witness $C'$. With $\delta = b/4$ and the respective exact-admissible nominal coefficients used in the pilot, the trial-potential changes are $+34.6259373$ and $+50.8120644$ N.mm. There are no equilibrium reaction torques or certified changes of the robust energy for both numbers. As shown in Figure 11 (a,b), the conceptual diagram of this fiber mechanism is original. If the axes are not orthogonal, then the stretch of two families of fibers of the same shear angle is equal, as shown under a normal biaxial stretch, where they are separated by a shear or twist coupling. This is an illustration of kinematics only and not an experimental image or equilibrium simulation.

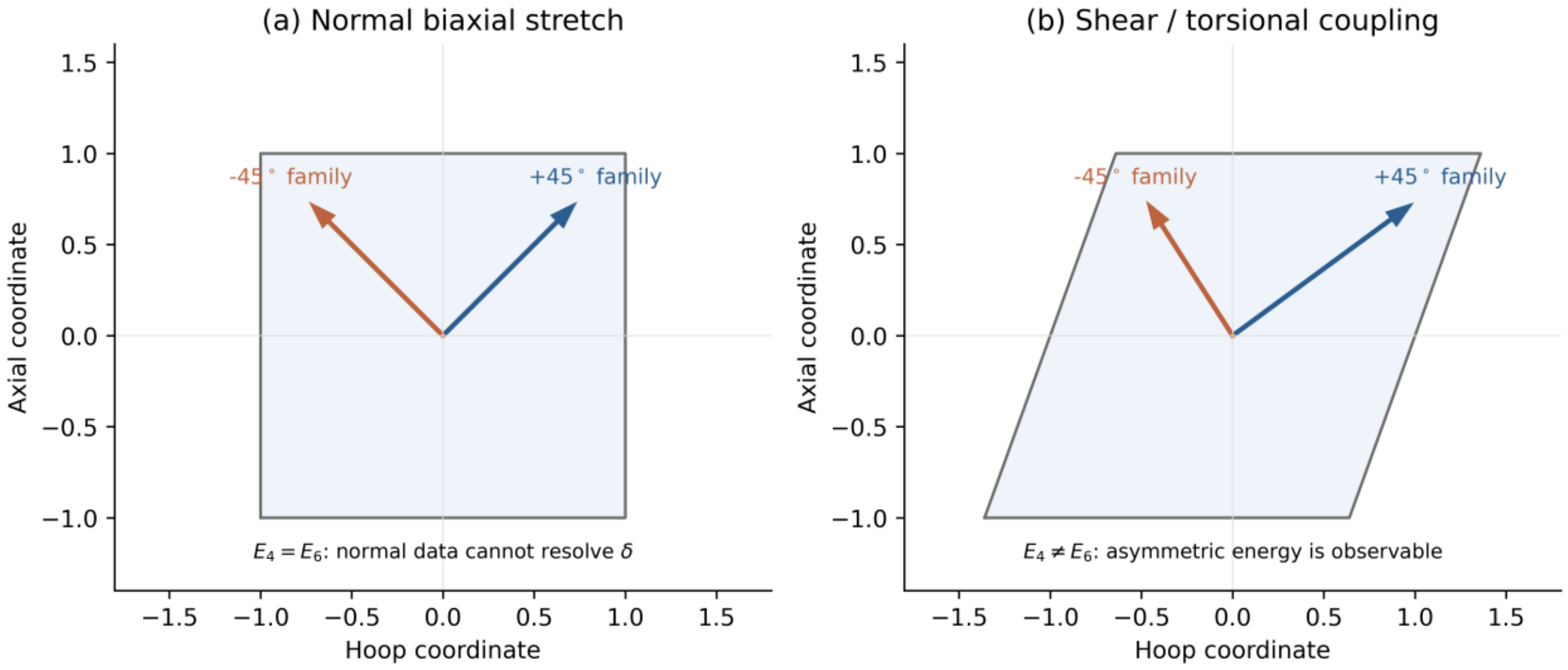

Figure 11. Original conceptual illustration of the fiber mechanism.

So, the result is directly applicable to the next experimental design. When a and b are increased in order to reduce $\delta$, there is a qualitatively new observational direction: that of shear/torque sensitivity probes. This builds upon and is not redundant with the focus on the visibility of high-order polynomial fibre stiffness by the base CSM.

## 9. Constitutive parameter sensitivity and uncertainty directions

### 9.1. Weighted sensitivity decomposition

In the case of the Softplus family of examples, the matrix of observations is the Jacobian of the normal stress with respect to $(\alpha, \beta)$ when the parameters \kappa are frozen. Creating a dimensionless weighted sensitivity matrix $S$ is achieved by dividing each row by its observed tolerance. This vector of singularities finds weak directions and strong directions locally, not like probabilistic confidence intervals.

$$S = \mathrm{diag}(\boldsymbol{\varepsilon}_D)^{-1} A_D, \tag{40}$$

$$S = U \Sigma V^T, \qquad \kappa_2(S) = \frac{\sigma_{\max}}{\sigma_{\min}}. \tag{41}$$

Table 7 presents the numerical decomposition of sensitivities in the coefficient space of the frozen-shape Softplus model. The widths are not statistical CIs but are merely deterministic. Sensitivity directions with weight for stress sensitivity directions overlaid on data-admissible polygons for SPI-QF are represented in Figure 12. The less sensitive the data is, the less sensitive the observation operator will be, while the width of the polygons also depends on the tolerance geometry. For both datasets, the numbers 2 are the rank numbers. The condition numbers are about 11.24 and 11.07. However, the finite condition number does not imply isotropic parameter precision: The polygon width along the weak direction is much wider than along the strong direction.

Table 7. Numerical sensitivity decomposition in the coefficient space of the frozen-shape Softplus model.

| Dataset | Rank | Weighted condition number | Weak-direction width (MPa) | Strong-direction width (MPa) |
| --- | --- | --- | --- | --- |
| $C$ | 2 | 11.244 | 0.236161 | 0.025631 |
| $C'$ | 2 | 11.074 | 0.143905 | 0.018579 |

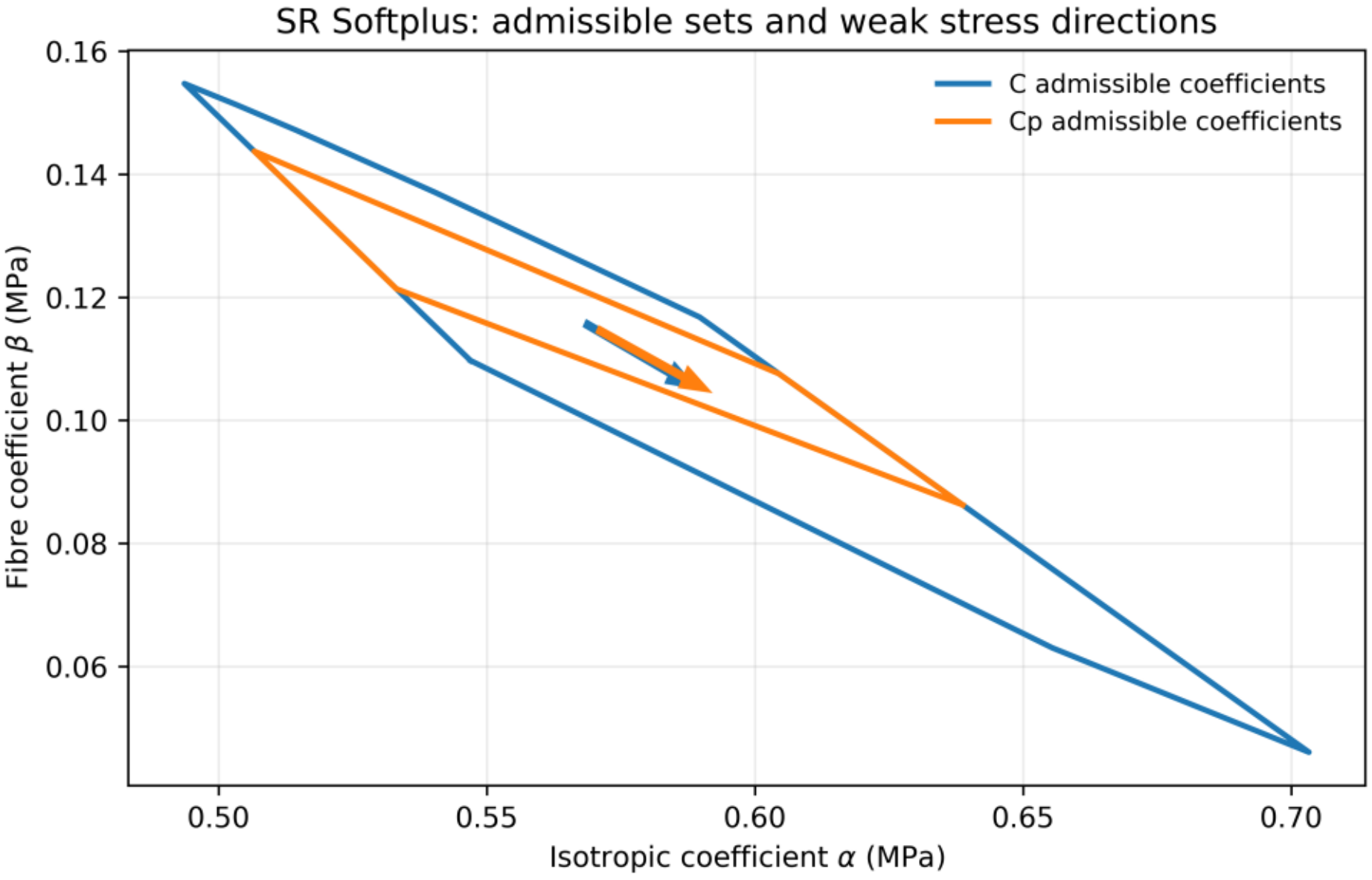

Figure 12. Weighted stress-sensitivity directions superposed on the data-admissible polygons for SPI-QF.

## 9.2. Structural occupation compared with observation sensitivity

The energy of a fixed trial state is linear in the two coefficients, with the gradient equal to two occupation integrals. Weak stress by itself doesn't mean strong energy at its poles. They are aligned by obtaining the occupation gradient by projecting it onto the weak right singular vector.

$$\nabla_{\theta} \Pi(\bar{\chi}; \theta) = \mathbf{m}_g(\bar{\chi}), \tag{42}$$

$$\eta = \frac{\left| \mathbf{m}_g \cdot \mathbf{v}_{\text{weak}} \right|}{\| \mathbf{m}_g \|_2 \| \mathbf{v}_{\text{weak}} \|_2}. \tag{43}$$

The range of numerical SPI-QF fixed-witness potentials over the admissible polygon is shown in Figure 13. Ranges are reduced as data are added (synthetic), do not involve confidence intervals or empirical prediction bands, but do involve deterministic bounds within a model family. The fixed-witness potential ranges contract when passing from $C$ to $C'$, but the amount depends on the witness occupation. This represents the correct comparison for a deterministic configuration-set shrinkage. It shows nothing about the same fractional reduction in any other geometry, load, or energy functional. Mechanically, directions of importance are observed experimentally throughout this literature, such as in robust optimization (Sacks & Sun, 2003; Lone et al., 2026; Bertsimas et al., 2011).

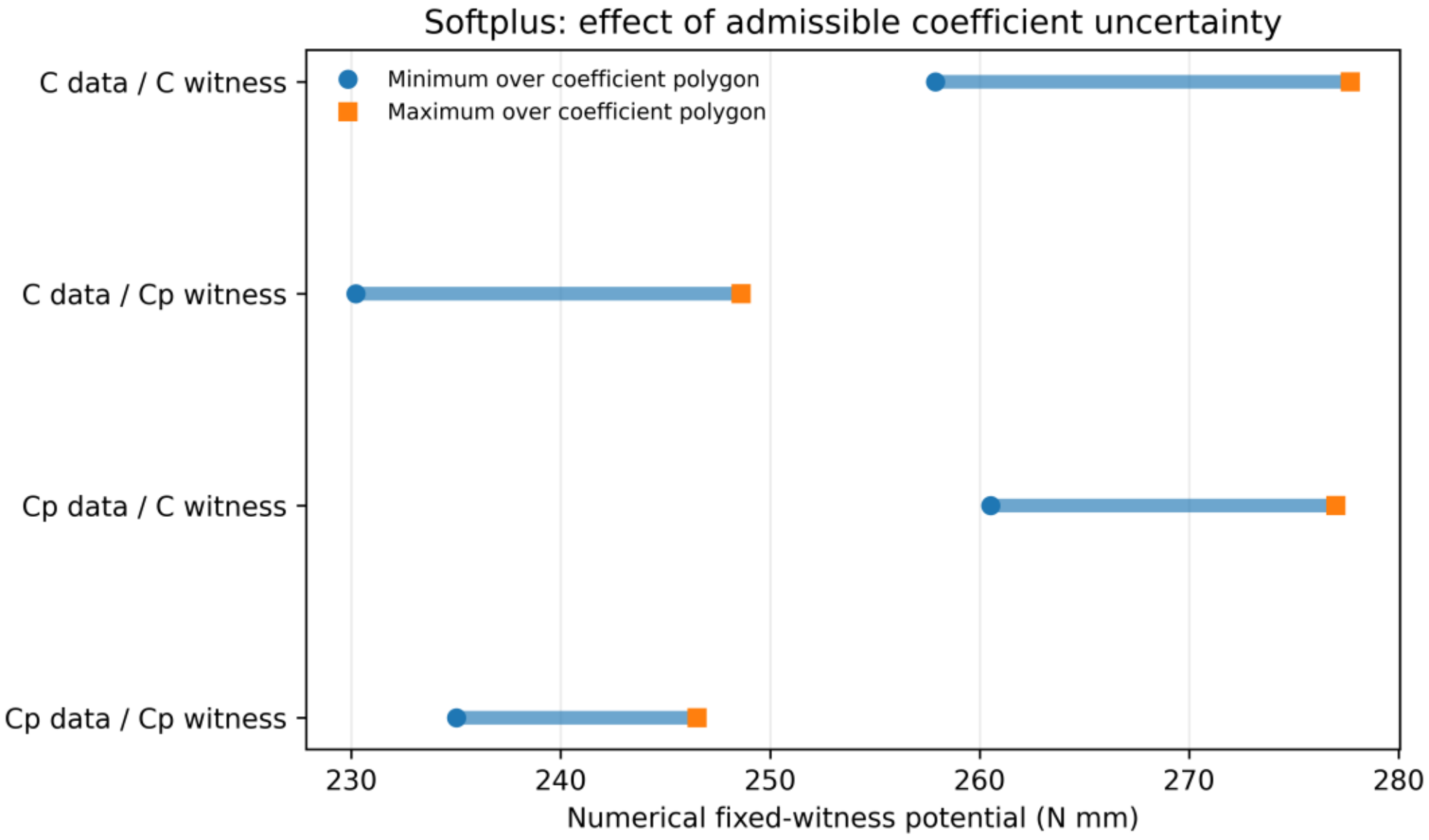

Figure 13. Range of numerical SPI-QF fixed-witness potentials over the admissible polygon.

## 10. A technically bounded route to lower certification

The Softplus scalar inequality also supplies a polynomial lower minorant. For every $x \geq 0$ and $\alpha, \beta \geq 0$, the transferred energy is bounded below by a combination of two existing CSM polynomial basis functions.

$$W_{\mathrm{SPI}}(\mathbf{F}; \alpha, \beta) \geq \alpha\kappa\Psi_1(\mathbf{F}) + \beta\Psi_5(\mathbf{F}). \tag{44}$$

For a single selected $\theta_L \in \Theta_D$, a valid pointwise lower estimate may eventually establish a bound on $\inf_{\chi} \Pi(\chi; \theta_L)$ and thereby bound the robust supremum from below. However, the lower minorant alone does not construct the required globally admissible dual multiplier fields or establish the pressure and boundary identities with certified integration for the new case. Such a construction hints that continuation of the original lower-bound machine would be possible, but does not certify a lower bound that is robust on the entire global.

$$\mathcal{W}(\Theta_D) \geq \inf_{\chi \in \mathcal{V}} \Pi(\chi; \theta_L) \geq \inf_{\chi \in \mathcal{V}} \underline{\Pi}(\chi; \theta_L), \quad \theta_L \in \Theta_D. \tag{45}$$

The previous pointwise Shor SDP pilots at ten locations within the PLI-QF baseline were successful, including one Arb check on a built local dual. A single Clarabel solve nonetheless stated the anymore than optimistic inaccurate; such caution is kept. Those pilots can't be described as a Softplus lower certificate. The polynomial minorant is a feasibility direction, but not a computed global lower bound (Goulart & Chen, 2006; Johansson, 2017; Lasserre, 2001; Parrilo, 2003). The original CSM seven-term global lower endpoints—395.957673 N mm for $C$ and 267.654724 N mm for $C'$—belong to different exact admissible laws.

## 11. Conclusion

In this study, an interface has been developed and independently tested, which could be reproduced to link ranked SR hyperelastic equations to the CSM analysis of an incompressible pressurized extended and twisted arterial tube. The PLI-QF comparator highlighted the issue of limiting the basis polynomial that could be included. SPI-QF provided a truly Non-polynomial Softplus term that met all observation constraints unchanged, and another two families of sources were SR-ranked that failed to meet the unchanged observation constraints when frozen under the source shapes. Two new family potentials were constructed from the archive, four additional numerical fixed-witness potentials and four additional archive-conditional upper envelopes, including the smallest upper of 248.816280 N.mm found in the original family and of 246.724741 N.mm found in the augmented family. A key future application of shear/torsion data is likely in the identification of a meaningful, separate antisymmetric fiber perturbation, rather than a demonstrated equilibrium torque response, remaining invisible under shear-free normal stress data. The methodological conclusion of the study is that there are three separate types of tests for a material law: constitutive discovery, admissibility or structural occupancy, and certifiability. Those tests only become useful to mechanics as the result of linking up to another, interpretable, SR expression, without losing the "proof of origin" or emphatically reducing the strength of the certificate. A conditional go is obtained within the context of one synthetic tissue benchmark, for more ambitious experimental and globally certified research.

**Data Availability:** Data will be available upon request from the corresponding author.

**Conflict of interest:** The authors do not declare any conflict of interest.